\documentclass[lettersize,journal,10pt,onecolumn]{IEEEtran}
\usepackage{changes}
\definechangesauthor[name={Cosmas}, color=orange]{C}
\usepackage{amsmath,amsfonts}
\usepackage{algorithmic}
\usepackage{color}
\usepackage{graphicx}
\usepackage[caption=false,font=footnotesize]{subfig}
\usepackage{pifont}
\usepackage{array}
\usepackage{xurl}
\usepackage{multirow}
\usepackage{array}
\usepackage{tabularx}
\usepackage{ragged2e}
\usepackage{textcomp}
\usepackage{stfloats}
\usepackage{booktabs}
\usepackage{stfloats}
\usepackage{pifont}
\usepackage[table,xcdraw]{xcolor}
\definecolor{headerblue}{RGB}{0,85,150}
\definecolor{rowblue}{RGB}{230,240,250}
\DeclareUnicodeCharacter{2713F}{}
\usepackage{url}
\usepackage{verbatim}
\usepackage{xurl}
\def\BibTeX{{\rm B\kern-.05em{\sc i\kern-.025em b}\kern-.08em
    T\kern-.1667em\lower.7ex\hbox{E}\kern-.125emX}}
\usepackage{balance}
\usepackage[table]{xcolor} 
\definecolor{headerblue}{RGB}{0,70,127} 
\definecolor{rowblue}{RGB}{230,242,255} 
\definecolor{midblue}{RGB}{179,205,227}   
\DeclareUnicodeCharacter{202F}{\,}
\usepackage[left=0.68in,right=0.673in,top=0.7in,bottom=1.05in]{geometry}
\usepackage{pgfplots}
\pgfplotsset{compat=1.17}

\begin{document}
\pagenumbering{gobble}

\bstctlcite{IEEEexample:BSTcontrol}

\title{\mbox{Satellite-Direct-to-Smartphone Connectivity}: Evolution, Enablers, and Agentic-AI Orchestration}

\author{Afsoon Alidadi Shamsabadi, Cosmas Mwaba, Ilyes Outaleb, and Halim Yanikomeroglu
\thanks{All authors are with the Carleton Non-Terrestrial Networks (Carleton-NTN) Lab, Department of Systems and Computer Engineering, Carleton University, Ottawa, ON, Canada.}}

\maketitle

\begin{abstract}
Non-terrestrial networks (NTN), particularly low Earth orbit (LEO) satellite systems, are advancing ubiquitous connectivity through satellite-direct-to-smartphone (SD2S) communications. Historically, satellite connectivity has relied on intermediate ground-based terminals or dedicated satellite handsets, limiting its accessibility and widespread adoption. Recent advances in satellite technologies and standardization have enabled a transition toward direct connectivity with conventional smartphones, initially supporting messaging and limited data services and increasingly targeting broadband communications. However, severe propagation losses and limited smartphone capabilities impose stringent link-budget constraints, limiting achievable data rates. Advanced antenna architectures and reconfigurable intelligent surfaces (RISs), together with spectrum sharing strategies, offer potential solutions but introduce interdependent decisions involving deployment, user association, beamforming, RIS control, and resource allocation across multiple timescales. In this work, we examine the evolution and current landscape of SD2S connectivity. To address these challenges, we propose an agentic artificial intelligence (agentic-AI) framework in which specialized agents operate under a central orchestrator to coordinate network optimization. We present a case study illustrating how enabling technologies and coordinated optimization progressively improve downlink and uplink data rates. Finally, we discuss open challenges and future directions toward autonomous, multi-layer SD2S networks.
\end{abstract}


\section{Introduction}
\IEEEPARstart{A}{chieving} \textit{ubiquitous connectivity} is a key objective of next-generation wireless networks, yet terrestrial infrastructure alone cannot provide the coverage required to realize this vision. This motivates the integration of non-terrestrial networks (NTN), encompassing aerial and space-based platforms that complement terrestrial infrastructure~\cite{divide}. Among space-based platforms, low Earth orbit (LEO) satellites are particularly attractive because their relatively low altitude enables lower propagation delays and stronger link budgets than higher-orbit systems. When integrated with terrestrial networks, these platforms introduce additional connectivity layers that can extend coverage to underserved and remote areas, laying the foundation for truly ubiquitous multi-layer connectivity~\cite{lev,NTNIntegration}. At the same time, attention has recently shifted beyond extending coverage to rural and remote areas toward leveraging NTN in urban environments, where they can complement terrestrial infrastructure to enhance network capacity and accommodate growing traffic demands.


Historically, satellite connectivity has relied on intermediate ground-based terminals or dedicated satellite handsets to provide end-user access. While these solutions enable connectivity beyond terrestrial network coverage, their infrastructure requirements, costs, and limited portability continue to hinder widespread adoption~\cite{10437580}. The emergence of satellite-direct-to-smartphone (SD2S), also referred to as direct-to-cell communications, marks a major evolution by enabling conventional smartphones to communicate directly with satellites without specialized user terminals~\cite{D2S6GNTN,D2SCommMag}. This evolution has the potential to transform smartphones from \textit{dual-mode} (Wi-Fi/cellular) into \textit{triple-mode} (Wi-Fi/cellular/satellite) devices, extending connectivity across rural, suburban, urban, and maritime environments. By enabling satellite operators to reach the existing smartphone user base, SD2S opens significant commercial opportunities. However, given the established role of terrestrial mobile network operators (MNOs), realizing these opportunities increasingly requires collaboration among satellite operators, MNOs, and spectrum holders, with commercial arrangements shaping spectrum access, resource sharing, and network coordination.


Despite these advances, stringent link-budget constraints remain a major bottleneck to achieving broadband SD2S connectivity, primarily due to the large propagation distances and limited transmit power and antenna gains of conventional smartphones~\cite{10437580}. Furthermore, the high orbital velocities of LEO satellites, of approximately $7.5$~km/s, introduce substantial Doppler shifts, complicating synchronization, channel estimation, and tracking. On the satellite side, increasing antenna gain alone is insufficient to overcome these challenges, as physical aperture, payload complexity, power consumption, beam-steering requirements, and deployment costs impose practical limitations. Consequently, achieving reliable, high-throughput SD2S connectivity requires the coordinated use of complementary technologies rather than relying on a single solution.
To address the link-budget limitations while enhancing coverage and network capacity, several emerging technologies can be leveraged, including advanced antenna architectures such as metamaterial-based phased arrays~\cite{meta}, distributed massive multiple-input multiple-output (DM-MIMO)~\cite{DMIMO}, and simultaneously transmitting and reflecting reconfigurable intelligent surfaces (STAR-RISs)~\cite{RIS}. 

Advanced antenna architectures can enhance directional gains, DM-MIMO can improve spatial diversity and enable coordinated transmission, and STAR-RISs can reshape propagation conditions to improve signal coverage. However, integrating these technologies introduces interdependent design decisions. Antenna configurations determine beam patterns and link gains; DM-MIMO requires coordinated beamforming, precoding, and power control; STAR-RISs involve joint optimization of transmission and reflection coefficients; and user association determines how users access and share these heterogeneous resources. 
These decisions operate across different timescales, from fast beamforming and resource allocation to medium-term user association and STAR-RIS control, and longer-term deployment and network planning. Consequently, broadband SD2S presents a coupled, multi-timescale optimization problem that poses significant scalability and coordination challenges for monolithic optimization and single-agent learning approaches. This highlights the need for a scalable coordination framework capable of managing heterogeneous technologies, adapting to changing network conditions, and reconciling interdependent decisions across multiple timescales.

To address this need, we explore the potential of \textit{agentic artificial intelligence (agentic-AI)}, in which autonomous, specialized agents make context-aware decisions, coordinate their actions, and adapt to dynamic network conditions~\cite{AgenticAIEarlyAccess}. While conventional hierarchical control typically relies on predefined task decompositions and coordination mechanisms, agentic-AI offers the potential to dynamically adapt task allocation, planning, and coordination strategies according to network conditions and operator objectives. In SD2S, the decisions that must be coordinated and their trade-offs change with satellite motion, traffic demand, blockage, and the agreements among multiple stakeholders. An agentic orchestrator can translate high-level operator intents, such as prioritizing emergency services or protecting a terrestrial operator, into objectives and constraints, decompose them into tasks for the agents relevant to the current context, and revise its plans based on agent feedback, without redesigning the control logic for each new scenario. 

To this end, we propose a hierarchical agentic-AI framework in which specialized agents address technology-specific optimization tasks according to their respective operating timescales, while a network-level orchestrator coordinates their decisions toward system-wide objectives. We envision hosting the orchestrator on a high-altitude platform station (HAPS)~\cite{HAPSSurvey,kuikel2025triplec}, leveraging its quasi-stationary position, broad coverage, and connectivity to terrestrial and satellite segments to facilitate network-wide coordination. A digital twin further supports this architecture by evaluating candidate decisions and estimating their network-level impact before implementation in the physical network. By decomposing heterogeneous optimization tasks into specialized yet globally coordinated decision-making processes, the proposed framework aims to enable scalable and adaptive operation of large-scale SD2S networks.


The main contributions of this work are summarized as follows:
\begin{itemize}
\item We trace the evolution of satellite-to-handset connectivity from dedicated satellite phones to broadband service on unmodified smartphones, and review the current SD2S landscape in terms of commercial systems, standardization, and spectrum regulation.
\item We analyze the SD2S link budget in terms of satellite antenna gain and bandwidth for both the downlink and the uplink, and show why broadband SD2S requires the coordinated use of multiple enabling technologies.
\item We examine advanced antenna architectures, STAR-RISs, and spectrum coexistence as complementary enablers, and characterize the coupled, multi-timescale decisions they introduce.
\item We propose a hierarchical agentic-AI framework with a HAPS-hosted large language model (LLM)-based orchestrator, a digital twin for decision validation, and semantic inter-agent communication, and illustrate the potential benefits of coordinated optimization through a multi-user case study.
\item We outline open challenges toward autonomous, multi-layer SD2S networks.
\end{itemize}

The remainder of this work is organized as follows. Section~\ref{sec:evolution} reviews the evolution of satellite-to-handset connectivity, including its standardization, and the current SD2S landscape. Section~\ref{sec:linkbudget} analyzes the SD2S link budget and capacity limitations. Section~\ref{sec:technologies} discusses the enabling technologies and their coupled design considerations. Section~\ref{sec:framework} presents the proposed agentic-AI framework, and Section~\ref{sec:casestudy} illustrates the gain of coordination through a multi-user case study. Section~\ref{sec:challenges} discusses open challenges and future research directions, and Section~\ref{sec:conclusion} concludes the work.

\section{From Satellite Phones to Broadband Smartphones}\label{sec:evolution}
\begin{figure}[t]
    \centering
    \resizebox{0.7\linewidth}{!}{%
\begin{tikzpicture}[>=latex, font=\scriptsize,
  era/.style={draw=#1!70!black, fill=#1!10, rounded corners=2pt, anchor=west,
              minimum width=4.35cm, minimum height=0.82cm, text width=4.2cm, align=left, inner sep=2.5pt},
  lim/.style={draw=#1!70!black, fill=#1!30, rounded corners=2pt, anchor=west,
              minimum width=2.55cm, minimum height=0.82cm, text width=2.4cm, align=center, inner sep=2pt}]
\node[font=\scriptsize\itshape, anchor=south] at (0.55,0.15) {Period};
\node[font=\scriptsize\itshape, anchor=south] at (3.42,0.15) {Phase};
\node[font=\scriptsize\itshape, anchor=south] at (7.05,0.15) {Main limitation};
\draw[->, thick] (1.12,-0.05) -- (1.12,-4.05);
\foreach \y/\p/\c/\t/\l in {
  -0.50/late 1990s/gray/{\textbf{Satellite handsets:} voice and kbps data on dedicated handsets}/{terminal size, cost, and power},
  -1.45/2022--2025/blue/{\textbf{Messaging on smartphones:} emergency SOS, text, and limited data}/{satellite aperture and bandwidth},
  -2.40/2026 onward/orange/{\textbf{Broadband on smartphones:}\\ large arrays, $\approx$100~Mbps peak demonstrated}/{coordination and coexistence},
  -3.35/Rel-21 onward/red/{\textbf{Native 6G NTN:} terrestrial and NTN designed together}/{autonomy and trust}} {
  \node[anchor=east, align=right] at (1.0,\y) {\p};
  \fill (1.12,\y) circle (1.6pt);
  \node[era=\c] at (1.25,\y) {\t};
  \node[lim=\c] at (5.75,\y) {\l};
}
\def\yr{-4.55}
\node[font=\scriptsize\itshape, anchor=east] at (1.0,\yr) {3GPP};
\draw[gray!70, thick] (1.25,\yr) -- (8.30,\yr);
\foreach \x/\r/\yy in {1.55/17/2022, 2.95/18/2024, 4.05/19/2025, 5.95/20/2027*, 7.85/21/2029*} {
  \fill (\x,\yr) circle (1.4pt);
  \node[above=1.5pt] at (\x,\yr) {Rel-\r};
  \node[below=1.5pt] at (\x,\yr) {\yy};
}
\end{tikzpicture}}
    \caption{Evolution of SD2S connectivity and its corresponding 3GPP milestones; asterisks denote projected dates.}
    \label{fig:timeline}
\end{figure}
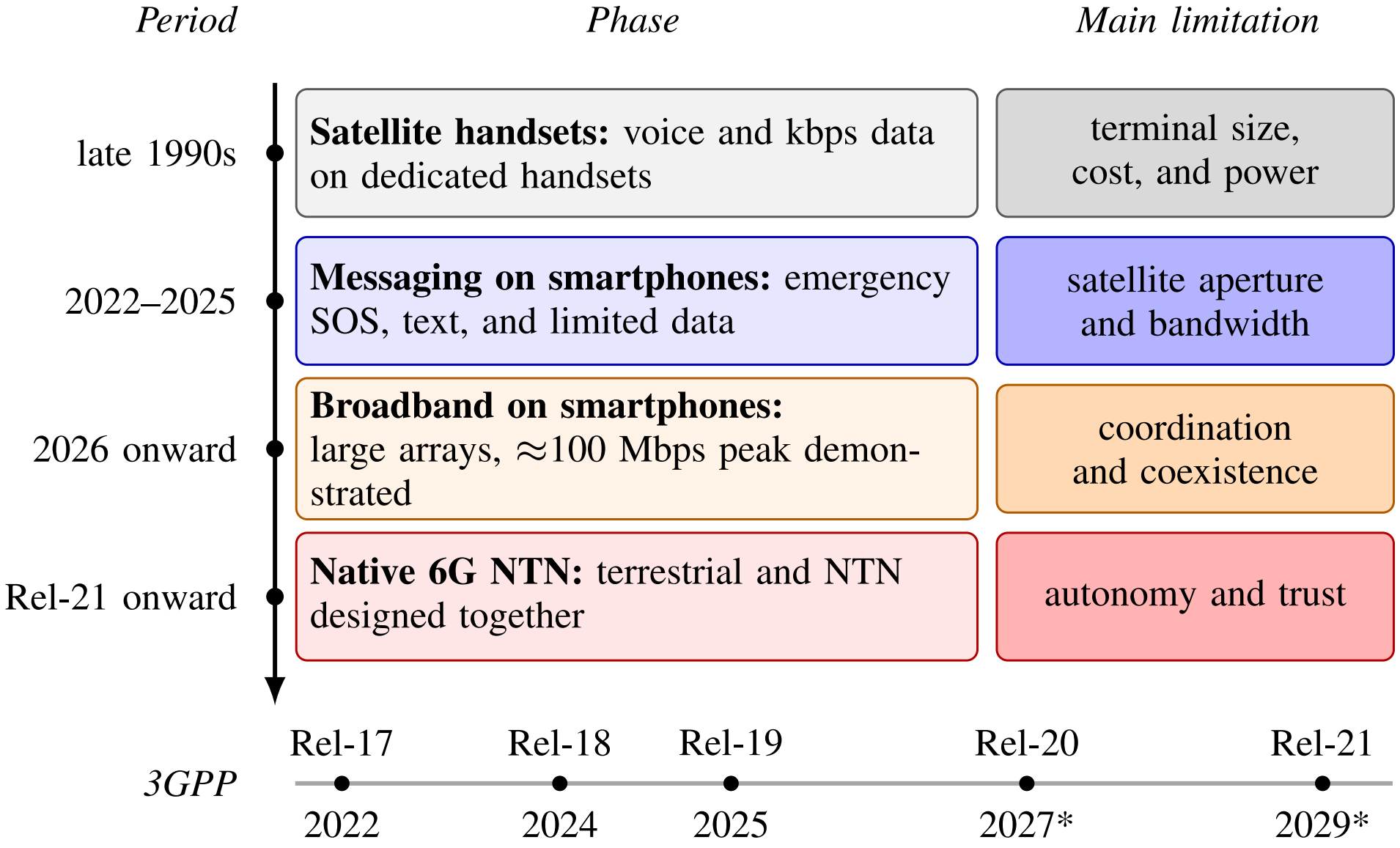

Direct connectivity between handheld devices and satellites is not a new concept. Over the past three decades, its development has been shaped by three key factors: the capabilities of satellite payloads and user devices, the availability of suitable spectrum, and the maturity of standards supporting satellite integration with cellular networks. Advances in any single factor have rarely been sufficient to enable widespread adoption. Rather, each phase of SD2S connectivity has been driven by the removal of a dominant bottleneck, only to encounter new technical or regulatory limitations. This section traces this evolution, as illustrated in Fig.~\ref{fig:timeline}, alongside the corresponding milestones of the 3rd Generation Partnership Project (3GPP). It then reviews the current SD2S landscape to identify the key challenges motivating the framework proposed in this work.

\subsection{Evolution of the SD2S Connectivity Paradigm}

The first generation of handheld satellite services emerged in the late 1990s, with LEO constellations enabling voice and low-rate data communication through dedicated satellite handsets. These terminals typically relied on specialized antennas and offered data rates of only a few kbps, while their size, cost, and power requirements limited their adoption to niche markets, including maritime, defense, and emergency communications. Moreover, their reliance on proprietary air interfaces and dedicated terminals kept satellite services largely separate from the cellular ecosystem.

Between 2022 and 2025, satellite connectivity began reaching mass-market smartphones. Emergency messaging services over LEO satellites and early commercial direct-to-cell offerings enabled text messaging and limited data connectivity on unmodified smartphones, in some cases leveraging spectrum licensed to terrestrial MNOs. However, limited satellite antenna apertures, available bandwidth, and link-budget constraints restricted the achievable data rates and service capabilities. Nevertheless, this phase demonstrated the feasibility of direct satellite connectivity with conventional smartphones, shifting greater attention toward satellite-side capabilities, spectrum availability, and network integration.

In parallel with these commercial developments, SD2S has been evolving from proprietary solutions toward standardized integration with cellular networks. Following initial 3GPP studies on NTN deployment scenarios, channel modeling, and candidate solutions for new radio (NR) over NTN, Release~17 introduced the first normative support for NR over NTN, establishing the foundation for standardized satellite access and defining adaptations to accommodate large propagation delays, Doppler effects, and radio-access procedures~\cite{3gpp21917}. Release~18 further enhanced NTN capabilities, including network-verified user equipment (UE) location, coverage improvements, and additional satellite frequency-band support~\cite{3gpp21918}. Release~19, frozen in December~2025, subsequently advanced NTN capabilities through enhancements targeting satellite access performance, regenerative payload architectures, and broader deployment scenarios~\cite{3gpp21919}. Together, these developments provide a foundation for closer integration between satellite and terrestrial networks, supporting the transition from isolated proprietary solutions toward interoperable, mass-market satellite connectivity.

Building on these advances, SD2S has entered a new phase of broadband development. Next-generation LEO satellites featuring phased arrays of approximately $223~\mathrm{m^2}$ have been deployed, representing a significant increase in satellite-side antenna aperture~\cite{ast2026bluebird}. Meanwhile, peak downlink speeds of $98.9$~Mbps have been demonstrated directly to unmodified smartphones using earlier-generation LEO satellite arrays~\cite{ast2026bluebird}. These milestones illustrate the growing potential of satellite-side advancements to support broadband SD2S connectivity. Nevertheless, achieving reliable and scalable broadband services remains challenging due to persistent link-budget limitations, constrained spectrum resources, and the complexity of coordinating heterogeneous network capabilities. Looking ahead, 3GPP Release~20 encompasses the 6G study phase alongside continued 5G-Advanced NTN enhancements, while Release~21 is expected to introduce the first normative 6G specifications~\cite{arxiv2026_6g}. Unlike NR NTN, which was standardized after the initial 5G specifications, 6G is expected to consider terrestrial and non-terrestrial integration from the early stages of its design~\cite{NTNIntegration}. This evolution creates opportunities for satellite access to become an integral component of future mobile networks rather than merely an extension of terrestrial coverage.

\subsection{The SD2S Landscape}

The transition toward broadband SD2S is taking place in an increasingly diverse ecosystem characterized by different satellite architectures, spectrum arrangements, and stakeholders. Satellite operators are pursuing distinct deployment strategies, ranging from large constellations with moderate antenna apertures to smaller constellations equipped with very large phased arrays~\cite{ast2026bluebird}. In October~2026, the U.S. Federal Communications Commission (FCC) granted partial authorization for a next-generation SD2S constellation comprising up to $15{,}000$ satellites operating at altitudes of approximately $326$--$335$~km~\cite{fcc2026sd2s}. 

Spectrum availability and coexistence with terrestrial networks remain defining challenges for SD2S. While regulators are considering additional spectrum allocations for direct-to-device services, sharing frequencies with terrestrial cellular networks introduces potential co-channel interference. Consequently, spectrum coexistence presents both regulatory and technical challenges, requiring careful coordination of satellite beam footprints, transmit power, and spectrum utilization to limit interference with terrestrial operations.
Beyond technical and regulatory considerations, the SD2S ecosystem increasingly involves multiple stakeholders, including satellite operators, MNOs, and spectrum holders. Their growing collaboration is reflected in partnerships between satellite operators and MNOs and in arrangements to pool spectrum resources for direct-to-device connectivity~\cite{D2SCommMag,Xue2025Spectrum}. Such arrangements introduce additional operational and coordination requirements, as network decisions must account for the potentially competing objectives and constraints of multiple stakeholders.

Taken together, the historical evolution and current SD2S landscape indicate a fundamental shift in the nature of the connectivity challenge. While earlier developments were largely driven by overcoming individual technological limitations, such as handset capabilities or satellite antenna apertures, broadband SD2S requires simultaneous consideration of stringent link budgets, spectrum coexistence, and heterogeneous network and stakeholder requirements. Addressing these interdependent challenges calls for coordinated technological and resource-management solutions rather than isolated improvements. Before exploring such coordination mechanisms, the following section examines one of the most fundamental technical constraints through a link-budget analysis of SD2S communications.

\begin{figure}[t]
    \centering
\includegraphics[width=0.7\linewidth]{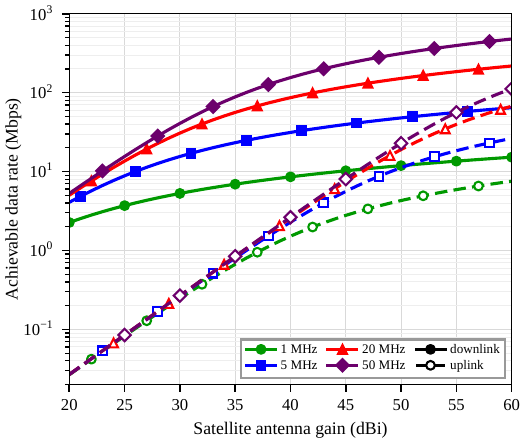}
    \caption{SD2S downlink (solid) and uplink (dashed) data rates versus satellite antenna gain at different bandwidths for a single user.}
    \label{fig:linkbudget}
\end{figure}

\section{The Link-Budget Challenge of Broadband SD2S}
\label{sec:linkbudget}
Despite recent advances in satellite technology, achieving broadband SD2S connectivity remains challenging, primarily due to stringent link-budget constraints. According to the 3GPP report~\cite{3gpp2020study}, an S-band ($2$~GHz) link between a smartphone and a LEO satellite at an altitude of $600$~km experiences approximately $170$~dB of total propagation loss, including free-space path loss (FSPL), ionospheric scintillation, atmospheric attenuation, and shadowing. Although satellites can partially compensate for these losses through higher transmit power and antenna gain, smartphones remain constrained by their limited antenna capabilities and transmit power. For instance, the 3GPP reference configuration~\cite{3gpp38821} considers a satellite transmit power of $48.8$~dBm and an antenna gain of $30$~dBi, compared with a smartphone antenna gain of $0$~dBi and a maximum transmit power of $23$~dBm. The same total propagation loss is assumed in both directions, with a smartphone noise figure of $7$~dB in the downlink and a satellite system noise temperature of $776$~K in the uplink~\cite{3gpp38821}. These asymmetries impose fundamental limitations on achievable data rates, particularly in the uplink.

\subsection{Downlink: The Trade-off Between Antenna Gain and Bandwidth}
Fig.~\ref{fig:linkbudget} illustrates the theoretical downlink data rates as functions of satellite antenna gain and bandwidth, based on Shannon capacity. Increasing antenna gain improves the achievable rate, but the benefit depends strongly on bandwidth. For example, increasing the gain from $30$ to $60$~dBi raises the rate at $1$~MHz from approximately $5$ to $15$~Mbps, compared with $41$ to $479$~Mbps at $50$~MHz. Although wider bandwidths enable higher rates, they also increase receiver noise power, reducing the signal-to-noise ratio (SNR) for a given received signal power. Consequently, the curves nearly converge at low antenna gains, where the link is power-limited and additional bandwidth offers diminishing returns.
This trade-off is particularly important for SD2S, where spectrum availability and satellite antenna apertures are constrained. At $2$~GHz, achieving $60$~dBi gain requires an effective aperture of approximately $1800~\mathrm{m}^2$, far exceeding conventional satellite arrays. Even a $223~\mathrm{m}^2$ array, comparable to emerging large LEO apertures~\cite{ast2026bluebird}, provides only $49$--$51$~dBi, depending on aperture efficiency. Further scaling presents challenges in spacecraft deployment, payload mass, power consumption, thermal management, and beam steering.
\begin{table}[t]
\centering
\caption{Upper Bound on the Number of Simultaneously Supported Users per Beam with 3 MHz Bandwidth.}
\label{tab:apps}
\footnotesize
\setlength{\tabcolsep}{1.9pt}
\resizebox{0.7\columnwidth}{!}{%
\begin{tabular}{@{}lccccccc@{}}
\toprule
\multirow{2}{*}{\textbf{Application}} & \textbf{Data rate} & \multicolumn{2}{c}{\textbf{30 dBi}} & \multicolumn{2}{c}{\textbf{45 dBi}} & \multicolumn{2}{c}{\textbf{60 dBi}} \\
\cmidrule(lr){3-4} \cmidrule(lr){5-6} \cmidrule(l){7-8}
 & \textbf{DL/UL (Mbps)~\cite{TR26925}} & \textbf{DL} & \textbf{UL} & \textbf{DL} & \textbf{UL} & \textbf{DL} & \textbf{UL} \\
\midrule
\textit{Beam capacity (Mbps)} & -- & \textit{11.3} & \textit{0.26} & \textit{26.0} & \textit{4.7} & \textit{40.9} & \textit{17.9} \\
\midrule
Voice (VoNR) & 0.0132/0.0132 & 856 & 19 & 1,969 & 356 & 3,098 & 1,356 \\
HD video call & 0.8/0.8 & 14 & 0 & 32 & 5 & 51 & 22 \\
FHD streaming & 3/-- & 3 & -- & 8 & -- & 13 & -- \\
4K streaming & 5/-- & 2 & -- & 5 & -- & 8 & -- \\
Cloud gaming & 5/1.5 & 2 & 0 & 5 & 3 & 8 & 11 \\
Live video upload & --/5 & -- & 0 & -- & 0 & -- & 3 \\
XR split rendering & 40/-- & 0 & -- & 0 & -- & 1 & -- \\
\bottomrule
\end{tabular}}
\par\vspace{2pt}{\scriptsize DL: downlink; UL: uplink; VoNR: voice over NR; HD: high definition; FHD: full HD; XR: extended reality. --: negligible traffic in that direction.}
\end{table}

The implications of these limitations become more evident when considering the data rate requirements of contemporary applications. Table~\ref{tab:apps} presents the theoretical maximum number of simultaneous users per beam for representative services, assuming a bandwidth of $3$~MHz. These values are obtained by dividing the Shannon capacity in each direction, calculated using the link budget of Fig.~\ref{fig:linkbudget}, by the lower end of the typical media data rate ranges reported by 3GPP~\cite{TR26925}, assuming negligible signaling overhead and that the entire beam capacity is allocated to the considered application. The uplink values further assume that the beam capacity is shared among users through time-division multiple access (TDMA). Under frequency-domain sharing, each user concentrates its transmit power over a narrower bandwidth, which can increase the aggregate uplink capacity in the power-limited regime. However, this cannot raise the data rate of a single user beyond the full-band capacity, which remains insufficient for interactive broadband services at $30$~dBi. While voice remains well supported, a $30$~dBi beam can serve only a few full high-definition (HD) video streams in the downlink, and uplink-intensive services such as HD video calls, cloud gaming, and live video upload cannot be supported at all. Increasing the satellite antenna gain to $45$ and $60$~dBi enables these services for a limited number of users, whereas extended reality (XR) split rendering remains largely beyond the reach of a single beam. Importantly, these results represent theoretical upper bounds, as implementation losses, non-nadir satellite geometry, interference, and protocol overhead can further reduce the number of simultaneously served users.

Besides antenna gain and bandwidth, orbital altitude also affects the link budget. Reducing the altitude from $600$ to $330$~km, as considered for next-generation SD2S constellations~\cite{fcc2026sd2s}, decreases the nadir FSPL by approximately $5$~dB, equivalent to a $5$~dB increase in antenna gain under otherwise identical link conditions. However, lower orbital altitudes reduce the coverage footprint and visibility duration of each satellite, requiring denser constellations to maintain continuous coverage and increasing handover frequency and network management complexity.

\subsection{Uplink: The Smartphone Power Bottleneck}

The uplink presents an even greater challenge due to the limited transmit power of conventional smartphones. Unlike the downlink, increasing bandwidth alone cannot overcome this limitation. As illustrated by the dashed curves in Fig.~\ref{fig:linkbudget}, which nearly overlap at low antenna gains, the achievable uplink data rate approaches the power-limited Shannon bound $P_{\mathrm r}/(N_0\ln 2)$ as bandwidth increases, where $P_{\mathrm r}$ is the received power and $N_0$ is the noise power spectral density. Under the reference link-budget assumptions, a satellite receive gain of $30$~dBi limits the uplink rate to approximately $0.27$~Mbps, even with abundant bandwidth.

Improving uplink performance therefore requires strengthening the received signal rather than simply allocating additional spectrum. At higher satellite receive gains, additional bandwidth becomes more beneficial, as reflected by the separation of the dashed curves in Fig.~\ref{fig:linkbudget}. For example, increasing the satellite receive gain to $45$~dBi raises the achievable rate over $20$~MHz to approximately $7.5$~Mbps. Alternatively, combining signals received by multiple cooperating satellites through DM-MIMO, discussed in Section~\ref{sec:technologies}, can improve the effective link budget without relying exclusively on a single large aperture. As an illustrative example, coherent combining across three satellites provides approximately $5$~dB of additional receive gain under ideal conditions, assuming equal link gains and perfect channel knowledge. These observations highlight the importance of satellite-side receive architectures for enabling interactive broadband services. Supplementary uplink carriers selected according to satellite elevation can further alleviate this bottleneck~\cite{shrestha2026sul}.

\subsection{From Link Rates to Network Capacity}

Beyond individual link performance, the available spectrum and satellite resources must be shared among the smartphones served by each beam. Interference, scheduling overhead, and imperfect channel conditions further reduce the throughput available to individual users. Consequently, broadband SD2S requires not only stronger individual links but also higher spatial reuse, narrower beams, and efficient user association and resource allocation.

Overall, the analysis demonstrates that broadband SD2S cannot be achieved by increasing satellite antenna gain or bandwidth independently. The downlink is constrained by the interplay between spectrum availability and physically realizable antenna apertures, while the uplink is particularly sensitive to the limited transmit power of smartphones. Addressing these coupled challenges motivates the use of advanced antenna architectures, cooperative satellite reception, and intelligent propagation control. The following section explores these enabling technologies and their potential to improve broadband SD2S connectivity.

\section{SD2S: Potential Technologies and Design Considerations}\label{sec:technologies}

This section discusses potential technologies that can help address the stringent link-budget limitations of SD2S communications. In particular, we consider advanced antenna architectures, including metamaterial-based phased arrays and DM-MIMO, together with STAR-RISs, as well as the coexistence of SD2S with terrestrial networks. These technologies provide complementary mechanisms for improving the physical or effective satellite-side aperture, extending spatial coverage, and controlling the propagation environment. We then examine the key design considerations and practical challenges associated with their integration into the network.

\begin{table*}[!t]
\centering
\caption{Design variables, dependencies, decision timescales, and challenges of the considered SD2S enabling technologies.}
\label{tab:comparison}
\renewcommand{\arraystretch}{1.0}
\setlength{\tabcolsep}{3pt}
\footnotesize
\renewcommand{\tabularxcolumn}[1]{p{#1}}

\begin{tabularx}{\textwidth}{
>{\RaggedRight\arraybackslash}p{2.0cm}
>{\RaggedRight\arraybackslash}p{3.2cm}
>{\RaggedRight\arraybackslash}p{3.2cm}
>{\RaggedRight\arraybackslash}p{2.6cm}
>{\RaggedRight\arraybackslash}X}

\rowcolor{headerblue}
\color{white}\textbf{Technology} &
\color{white}\textbf{Key Design Variables} &
\color{white}\textbf{Principal Dependencies} &
\color{white}\textbf{Decision Timescale} &
\color{white}\textbf{Challenges}\\

\midrule

\textbf{Metamaterial-Based Phased Array Antennas} &
Beam direction/scanning angle; element excitation magnitude and phase; polarization; radiation-pattern/sidelobe control; phase-shifter configuration &
Element spacing and mutual coupling; scan angle; feeding network; calibration; thermal state &
\textbf{Fast:} beamforming weights \newline
\textbf{Medium:} beam and user configuration &
Mutual coupling and scanning blindness; system-integration complexity; heat dissipation; calibration and phase drift; gain degradation at large scanning angles \\

\midrule

\textbf{DM-MIMO} &
Cooperating-satellite subset; cluster coordination; cooperative transmission and precoding strategy; power allocation; local/centralized processing &
Satellite geometry/channel conditions; CSI; synchronization accuracy; inter-satellite link availability and signaling capacity &
\textbf{Fast:} precoding and power control \newline
\textbf{Medium/slow:} cluster formation and reconfiguration &

CSI aging; inter-satellite synchronization; signaling and computational overhead; dynamic clustering/subset selection \\

\midrule

\textbf{STAR-RIS} &
Surface selection/deployment; operating protocol; transmission/reflection amplitude and phase coefficients; element mode selection or time allocation &
Satellite–surface–user geometry and orientation; CSI; blockage and user locations; selected operating protocol &
\textbf{Fast:} element coefficients/protocol control \newline
\textbf{Medium:} surface selection and user association &
Channel-estimation and pilot overhead; deployment/location design; large number of design variables; synchronization/implementation complexity for time switching \\

\midrule

\textbf{Spectrum Sharing and Coexistence} &
Beam footprint and sidelobe levels; satellite and UE transmit-power limits; time/frequency/spatial spectrum sharing &
Terrestrial cell locations and load; regulatory limits; spectrum-holder agreements &
\textbf{Medium:} power and footprint limits \newline
\textbf{Slow:} spectrum-sharing policies &
Interference measurement and reporting; heterogeneous regulatory requirements; multi-operator coordination \\

\bottomrule

\end{tabularx}
\end{table*}
\subsection{Advanced Antenna Architectures}

Smartphones typically employ compact, low-gain antennas, which severely limits their ability to support broadband SD2S communications in both downlink and uplink directions. Satellite-side antennas must therefore provide sufficient gain to compensate for the constrained smartphone link. Conventionally, large phased arrays are deployed on satellites to generate narrow, high-gain, and steerable beams. However, their large physical size introduces high design and manufacturing costs, increased power consumption, complex folding mechanisms for launch, and constraints on radiating-element spacing and beam-scanning capabilities~\cite{meta}. These limitations motivate the development of more compact and efficient antenna architectures for broadband SD2S.

\begin{itemize}
\item{\textit{Metamaterial-Based Phased Array Antennas:}}
Metamaterials are artificially engineered structures with tailored electromagnetic properties. When integrated into phased arrays, metamaterial-based designs can, depending on the implementation, enable compact and low-profile antenna architectures while supporting broadband operation and flexible beam steering. The materials can also reduce inter-element mutual coupling and sidelobes, reduce phase-shifter requirements, and enable wider beam-scanning ranges~\cite{meta}. These properties are particularly attractive for SD2S, where satellite payload constraints must be balanced against the need for narrow, high-gain beams. Metamaterial-enabled arrays can further support circularly polarized and potentially polarization-reconfigurable designs, helping to mitigate polarization mismatch caused by the varying orientation of smartphones. Since antenna gain is reciprocal, the same aperture also increases the receive gain in the power-limited uplink, where, as shown in Section~\ref{sec:linkbudget}, it has an even larger impact on the achievable data rate.

\item{\textit{DM-MIMO:}}
DM-MIMO extends the MIMO concept to the space segment by enabling multiple satellites connected through low-latency free-space optical (FSO) inter-satellite links (ISLs) to collaboratively serve users~\cite{DMIMO}. In the uplink, signals received by cooperating satellites may be jointly processed through the cluster coordinator satellite, while in the downlink, coordinated transmission can provide spatial diversity or, with sufficiently accurate synchronization, coherent array gain. Uplink combining is particularly attractive because it does not require the satellites to be phase-synchronized for transmission, although the received signals or their soft estimates must be exchanged over the ISLs. This cooperation creates a distributed virtual aperture across multiple satellite platforms, reducing reliance on a single very large deployable antenna while improving spatial diversity and achievable throughput~\cite{DMIMO}. However, these gains come at the cost of stringent synchronization, channel state information (CSI) exchange, ISL-capacity, and coordination requirements, particularly as cluster membership and the set of cooperating satellites evolve with the constellation.
\end{itemize}

\subsection{STAR-RISs}
Dense urban environments pose a significant challenge to SD2S communications because tall buildings can obstruct the line-of-sight path between LEO satellites and smartphones, resulting in severe shadowing losses. Reconfigurable intelligent surfaces (RISs) provide programmable metasurfaces that manipulate the amplitude and phase of incident electromagnetic waves to create controllable propagation paths~\cite{RIS}. Conventional reflecting-only RISs primarily manipulate propagation within the reflection half-space, limiting their ability to serve users located on the opposite side of the surface. STAR-RISs overcome this limitation by controlling both transmitted and reflected components, enabling users on both sides of the surface to be served. When deployed on building facades, billboards, or other elevated structures, STAR-RISs could redirect satellite signals toward users whose direct links are obstructed, extending SD2S coverage in dense urban environments. More advanced active STAR-RIS variants could further strengthen weak redirected links through amplification, while transparent or window-integrated implementations may offer additional opportunities for extending satellite connectivity toward indoor users. For reciprocal passive STAR-RISs, suitable surface configurations may also enhance the uplink of blocked users, subject to the uplink and downlink operating frequencies and the surface response. This is critical given the limited transmit power of smartphones.

\subsection{Spectrum Sharing and Coexistence}
Spectrum sharing offers an opportunity to improve spectrum utilization by allowing SD2S and terrestrial mobile networks to operate over common frequency resources~\cite{D2S6GNTN,Xue2025Spectrum}. Depending on the applicable spectrum arrangements, sharing can be achieved through coordinated time-, frequency-, and spatial-domain resource allocation. However, such arrangements introduce interference-management challenges, making spectrum coexistence a critical requirement for reliable operation. In particular, satellite downlink transmissions may interfere with co-channel terrestrial users, while simultaneous SD2S uplink transmissions may cause aggregate interference at terrestrial base stations when the terrestrial uplink band is shared. 

Ensuring coexistence requires interference-aware coordination of satellite beam footprints and sidelobes, transmit power, and resource allocation to satisfy applicable interference-protection limits~\cite{Xue2025Spectrum}. These decisions must also account for terrestrial network coverage, traffic conditions, and spectrum-sharing agreements, which may differ across operators and regulatory jurisdictions. Thus, while spectrum sharing provides opportunities for more efficient utilization of available frequency resources, coexistence imposes constraints on how these resources can be used. Together, they introduce cross-cutting design considerations that couple antenna configuration, user association, and resource allocation across satellite and terrestrial networks.

\subsection{Design Considerations}

The technologies described above have the potential to improve the SD2S link budget, but their benefits depend critically on how they are configured. Each introduces distinct design variables. For advanced phased-array antennas, these include beam steering and scanning, radiation-pattern and sidelobe control, polarization, and phase-shifter configuration~\cite{meta}. DM-MIMO introduces decisions related to cooperating satellite selection, cluster coordination, synchronization, and inter-satellite information exchange~\cite{DMIMO}. For STAR-RISs, the main variables include surface selection, operating protocol, and transmission and reflection amplitude and phase coefficients, with energy splitting, mode switching, and time switching providing different operating modes~\cite{RIS}. Table~\ref{tab:comparison} summarizes representative design variables, their dependencies, decision timescales, and associated challenges.

Beyond technology-specific configurations, network-level decisions include user association, resource and power allocation, service prioritization, and technology selection. These decisions are closely coupled and operate at different timescales. For example, forming more beams can increase the number of served users but reduce the gain or power available per beam, while enlarging a DM-MIMO cluster can improve the effective aperture at the cost of greater CSI exchange and synchronization overhead. Similarly, increasing bandwidth raises the noise floor, requiring greater received power to maintain a given SNR, as illustrated in Fig.~\ref{fig:linkbudget}. Moreover, beamforming weights and STAR-RIS coefficients may require frequent adaptation to channel variations, whereas satellite clustering, user association, and service policies typically evolve over longer timescales.

These interdependencies make SD2S optimization inherently hierarchical, multi-timescale, and context-dependent. Higher-level decisions, such as satellite association, cluster formation, and technology activation, shape the operating conditions for lower-level beamforming, power allocation, and STAR-RIS configuration. At the same time, decisions must account for satellite visibility, user distribution, traffic demand, and constellation topology while satisfying heterogeneous service requirements for data rate, latency, reliability, and coverage. Optimizing individual technologies independently may lead to conflicting decisions and suboptimal network-wide performance, whereas centralized joint optimization can become computationally prohibitive in large-scale deployments. These challenges motivate the agentic-AI framework introduced in the following section, which aims to coordinate specialized decision-making processes while accounting for their interdependencies and different operating timescales.

\section{Proposed Agentic-AI Framework for Scalable Broadband SD2S}
\label{sec:framework}
\begin{figure*}[!hbt]
    \centering
    \includegraphics[width=\textwidth]{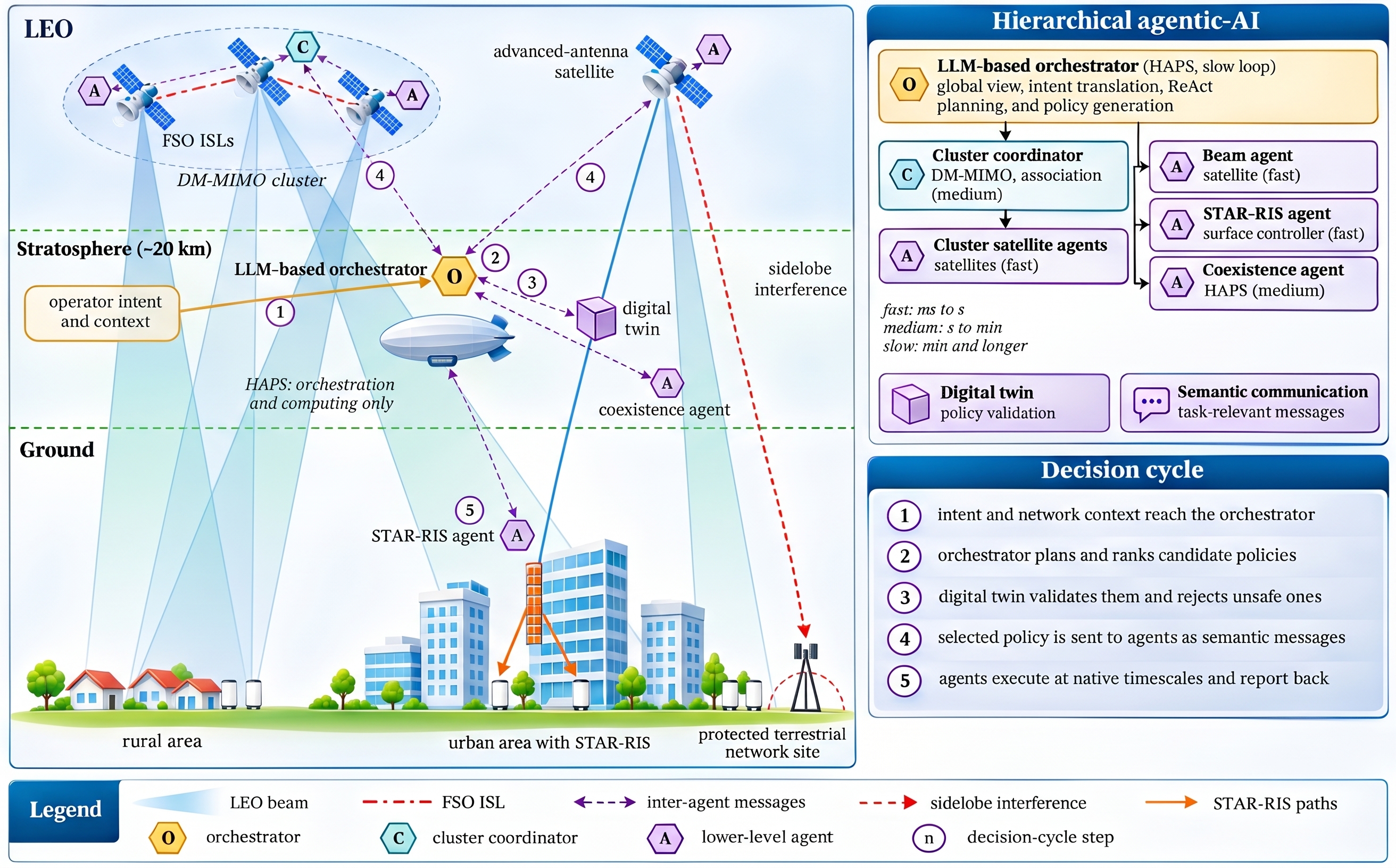}
    \caption{Proposed hierarchical agentic-AI framework for broadband SD2S. The HAPS-hosted LLM-based orchestrator coordinates technology-specific agents through semantic messages and evaluates candidate policies using a digital twin. Numbered markers indicate the steps of the decision cycle.}
    \label{fig:agentic_ai_architecture}
\end{figure*}

To address the design challenges discussed in the previous section, we propose a hierarchical agentic-AI framework that distributes technology-specific optimization tasks among specialized agents while maintaining network-wide coordination through a high-level orchestrator. As illustrated in Fig.~\ref{fig:agentic_ai_architecture}, the framework integrates a HAPS-hosted, LLM-based orchestrator, distributed technology-specific agents, task-oriented semantic communication, and a digital twin for evaluating candidate network policies. Rather than directly controlling individual transmissions, the orchestrator translates network-wide objectives into policies and operational constraints, enabling specialized agents to autonomously optimize their assigned functions at their respective timescales.

\subsection{Hierarchical Agentic-AI Architecture}
The proposed architecture consists of two complementary decision-making levels: a network-level orchestrator responsible for global coordination and distributed specialized agents responsible for technology-specific optimization. This separation enables the framework to combine broad network awareness with localized, computationally efficient decision-making.
At the highest level, the orchestrator maintains a regional network-wide view encompassing satellite resources, terrestrial infrastructure, user distribution, traffic demands, and quality-of-service (QoS) requirements. Based on this information, it establishes network-level policies, resource budgets, and operating constraints for specialized agents while coordinating their decisions to achieve system-wide objectives. These objectives may include improving aggregate throughput, enhancing minimum user data rates, balancing traffic loads, reducing energy consumption, and prioritizing latency-sensitive or emergency services.

At the lower level, specialized agents manage individual enabling technologies according to their functional responsibilities. For example, beam agents optimize beamforming and precoding parameters using local CSI, while the DM-MIMO cluster coordinator and cluster satellite agents determine cooperative transmission configurations and serving-node assignments. Similarly, STAR-RIS agents manage surface selection and coefficient optimization, and the coexistence agent coordinates interference-related constraints between satellite and terrestrial networks. Each agent operates within the objectives and constraints established by the orchestrator while retaining autonomy over its local optimization process.

This hierarchical organization accommodates the heterogeneous decision timescales identified in Table~\ref{tab:comparison}, with agent placement and operational timing discussed further in Section~\ref{subsec:agent_placement}. Building on recent developments in hierarchical architectures combining LLM-based planning with reinforcement learning (RL)-based execution~\cite{11370843}, the proposed framework employs LLM-based reasoning for high-level coordination while allowing specialized agents to utilize RL, other learning-based methods, or conventional optimization algorithms according to their computational requirements.

\subsection{Agentic-AI Reasoning, Planning, and Coordination}
The central role of the orchestrator is to translate heterogeneous network information and service requirements into coordinated decisions across multiple enabling technologies. LLMs can support this function by interpreting high-level service intents, reasoning over heterogeneous contextual information, and generating structured plans for specialized agents~\cite{11370843}.
In the proposed framework, the orchestrator follows a reasoning and planning process inspired by agentic paradigms such as reasoning and acting (ReAct). Rather than directly solving physical-layer optimization problems, it decomposes network-wide objectives into technology-specific tasks, identifies their interdependencies, and establishes priorities and constraints for their execution. For example, a network-wide throughput objective may be translated into beam coverage targets, cooperative transmission requirements, resource allocation priorities, and interference constraints for the corresponding agents. Conflicting objectives, such as user fairness versus interference protection of co-channel terrestrial networks, can be expressed in the intent as weighted utilities and hard constraints, so that the orchestrator resolves such trade-offs explicitly. Unlike a fixed hierarchical controller, the orchestrator decomposes each intent into tasks, revises its plans according to agent feedback, and delegates subproblems to the agents best suited to them.

Such coordination is essential because decisions made by individual agents can affect the performance of other technologies. For instance, a beamforming configuration that improves received signal quality for one group of users may increase interference to neighboring cells or affect STAR-RIS-assisted links. Similarly, changes in cooperative satellite clusters may influence resource utilization and user association. The orchestrator accounts for these interactions when establishing agent objectives, promoting regional network-wide performance rather than isolated local improvements.

To support efficient coordination, we further envision task-oriented semantic communication among the orchestrator and specialized agents. Instead of exchanging complete raw network measurements, agents communicate compact representations of decision-relevant information, such as aggregated interference indicators, resource utilization, QoS satisfaction levels, and optimization outcomes. In return, the orchestrator provides performance targets, operating constraints, and coordination priorities. By limiting information exchange to what is necessary for the corresponding decisions, this approach has the potential to reduce signaling overhead without requiring the orchestrator to continuously collect fine-grained CSI or directly control fast-timescale transmission parameters.

\subsection{Agent Placement and Multi-Timescale Operation}\label{subsec:agent_placement}
Fig.~\ref{fig:agentic_ai_architecture} summarizes the agents of the proposed framework, the enabling technologies they control, and their proposed hosting locations. Agent placement is determined by computational requirements, information dependencies, and decision timescales. Fast-timescale agents are placed close to the resources they control, enabling them to respond to channel variations using locally available information. For instance, beam agents can operate on the corresponding satellites, while STAR-RIS agents can be hosted at their surface controllers. Agents responsible for coordination across multiple transmission entities, such as the DM-MIMO cluster coordinator and the coexistence agent, can operate on a coordinating satellite or on the HAPS, respectively, where broader regional information can be collected.

For network-level orchestration, we envision a HAPS-hosted LLM-based agent. The quasi-stationary operation and broad coverage of HAPS, together with their potential edge-computing capabilities, make them promising candidates for coordinating terrestrial and non-terrestrial network segments. Hosting the orchestrator on a HAPS can also shift computationally intensive reasoning and planning away from resource-constrained smartphones and satellites while providing a regional coordination point for distributed agents. Nevertheless, the proposed hierarchical architecture is not restricted to HAPS-based orchestration, which may alternatively be supported by terrestrial edge or cloud platforms.

The orchestrator operates on a slower timescale than technology-specific agents, updating policies over intervals of minutes or longer, depending on network dynamics and computational requirements. Rather than directly controlling individual transmissions, it establishes objectives and constraints that remain applicable over multiple local optimization intervals. Meanwhile, beam, cluster satellite, and STAR-RIS agents can update their configurations at millisecond timescales, limiting the dependence of fast-timescale operations on LLM inference and inter-agent communication delays.

The orchestration delay must nevertheless be compatible with LEO dynamics. Each decision cycle involves collecting semantic reports, LLM-based planning, digital-twin validation, and policy distribution, with inference and validation potentially dominating the delay. Although a cycle duration of a few seconds may be achievable with compact models and parallel processing, this requires implementation-level validation. During this interval, the digital twin can account for predictable satellite motion using orbital ephemerides and evaluate candidate policies for their expected execution time. Previously validated policies remain active until updated decisions become available, allowing fast local control to continue uninterrupted.

\subsection{Digital-Twin-Assisted Decision Cycle}
To support coordinated and informed network-wide adaptation, the proposed framework integrates a digital twin into the orchestration process. Digital-twin-based network management has also been investigated for 6G NTN, particularly for resource allocation and AI-assisted network optimization~\cite{AlHraishawi2025DTNTN}. In the SD2S context, the digital twin provides a virtual representation of the network, incorporating relevant information about network topology, resource availability, propagation conditions, traffic distribution, and the operation of the enabling technologies.

The orchestrator uses this virtual environment to perform \textit{what-if} evaluations of candidate high-level policies before distributing them to specialized agents. Such pre-deployment evaluation has been explored in digital-twin-assisted radio access network (RAN) management, where hypothetical configurations are assessed before their application to the operational network~\cite{Riggio2026WhatIf}. In the proposed SD2S framework, candidate policies are compared based on their predicted effects on throughput, coverage, interference, and resource utilization, and screened against predefined operational and regulatory constraints.

As illustrated in Fig.~\ref{fig:agentic_ai_architecture}, the decision cycle comprises five main stages:

\begin{enumerate}
    \item \textit{Context acquisition:} The orchestrator collects network-wide context, service requirements, and task-relevant feedback from the distributed agents.

    \item \textit{Policy generation:} Using LLM-based reasoning and planning, the orchestrator decomposes network-level objectives into candidate policies and constraints for the specialized agents.

    \item \textit{Digital-twin evaluation:} Candidate policies are evaluated in the digital twin to estimate their network-wide performance and assess compliance with predefined operating constraints.

    \item \textit{Policy distribution:} The selected policy is communicated to the relevant agents through structured semantic messages, specifying their respective objectives, constraints, and coordination requirements.

    \item \textit{Local execution and feedback:} The specialized agents execute their optimization tasks at their native timescales and report task-relevant performance indicators to the orchestrator, enabling subsequent policy adaptation.
\end{enumerate}

During execution, each agent operates within its assigned constraints, while previously validated policies can provide fallback configurations if new policies fail verification or the orchestrator becomes temporarily unavailable. Since twin predictions cannot guarantee compliance, local agents always enforce hard power and interference limits.

To illustrate the coordination process, consider an urban region experiencing increased SD2S traffic demand. The orchestrator identifies the resulting capacity requirements and generates a coordinated policy involving satellite beam configurations, DM-MIMO clustering, and STAR-RIS activation. The corresponding specialized agents optimize their assigned parameters while respecting shared interference and resource constraints. Before deployment, the candidate policy is evaluated in the digital twin to estimate its effect on user throughput, coverage, and terrestrial coexistence. Following deployment, the agents report performance indicators that allow the orchestrator to adjust subsequent policies as traffic conditions evolve.

The proposed architecture can also build on the O-RAN Alliance architecture, whose hierarchy of control loops maps naturally onto the timescales in Fig.~\ref{fig:agentic_ai_architecture}. The slowest timescale, including the orchestrator, can be implemented as rApps hosted on the non-real-time RAN intelligent controller (Non-RT RIC), which operates on control loops above $1$~s and conveys policies to lower layers through the A1 interface. Medium-timescale coordination tasks, such as cluster formation, user association, and coexistence management, can be implemented as xApps hosted on the near-real-time RIC (Near-RT RIC), which acts on RAN nodes over the E2 interface within $10$~ms to $1$~s, for their sub-second components, and as rApps for slower adjustments. Together, the network analytics and policy-management capabilities of these controllers provide natural integration points for hierarchical orchestration and distributed decision-making~\cite{Riggio2026WhatIf}. Decisions of the lower-layer optimization agents, such as beamforming and STAR-RIS configuration, fall below both of these timescales and can therefore be integrated as dApps executed directly at the RAN nodes~\cite{dOro2022dApps}.

Overall, the proposed framework moves beyond the independent optimization of individual enabling technologies by introducing a coordinated, hierarchical decision-making architecture. The combination of LLM-based network-level orchestration, autonomous technology-specific agents, multi-timescale operation, semantic information exchange, and digital-twin-assisted evaluation provides a foundation for scalable and adaptive broadband SD2S operation. Section~\ref{sec:casestudy} illustrates the gain of such coordination in a simple multi-user scenario.

\section{Case Study}\label{sec:casestudy}

In this section, we provide a simple multi-user scenario to illustrate the benefit of coordinating the enabling technologies. We consider a $30\times30~\mathrm{km^2}$ area served by a $600$~km LEO satellite at $2$~GHz, with $20$~MHz in each direction and $100$ active smartphones, half of which are located in a dense urban core of $3$~km radius, where $60\%$ of them experience an additional $20$~dB blockage loss. The conventional SD2S configuration uses a single $30$~dBi beam with a transmit power of $48.8$~dBm. The enhanced configurations use a $45$~dBi metamaterial-based array with nine beams sharing the same total power and four-color frequency reuse, $20$ STAR-RISs in the urban core, and three-satellite DM-MIMO, which provides $8.8$~dB of downlink gain under $30^\circ$ phase errors and $4.8$~dB of uplink combining gain, with each satellite retaining its own power budget, and serves at most $10$ users owing to the limited ISL capacity. In the uncoordinated configuration, beams, power, and bandwidth are fixed, and each technology is controlled by its own agent: each side of a STAR-RIS serves its strongest nearby user, and DM-MIMO serves the users with the strongest direct links. In the orchestrated configuration, the same hardware is coordinated as in Section~\ref{sec:framework}: the orchestrator sets the power and bandwidth of each beam according to its load, while the beam, DM-MIMO cluster, and STAR-RIS agents adapt the beam placement, user association, and the users served by DM-MIMO and STAR-RISs toward a common network utility, with each decision screened in the digital twin. In this study, the orchestrator decisions are produced by a rule-based iterative procedure rather than an LLM, so the results quantify the gain of coordination rather than that of LLM-based reasoning. All results are averaged over $100$ random user distributions.

\begin{figure}[t]
    \centering
    \includegraphics[width=0.7\linewidth]{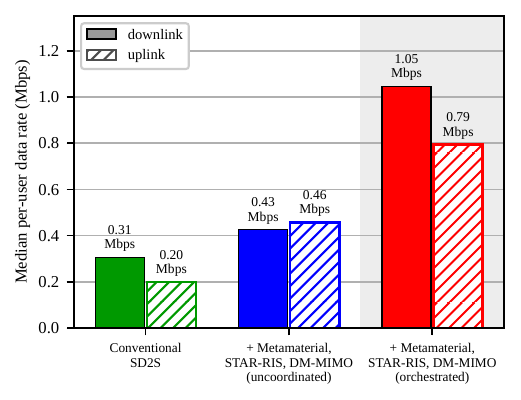}
    \caption{Impact of enabling technologies and coordination on the median per-user downlink and uplink data rates.}
    \label{fig:casestudy}
\end{figure}

Fig.~\ref{fig:casestudy} shows the median per-user data rates. The conventional configuration achieves only $0.31$~Mbps in the downlink and $0.20$~Mbps in the uplink. Without coordination, the enhanced configuration raises these rates to $0.43$ and $0.46$~Mbps, mostly owing to the metamaterial-based array, whereas STAR-RISs and DM-MIMO together add only $3\%$ in the downlink and $2\%$ in the uplink, since their agents serve users that are already well served. With identical hardware, orchestration raises the median rates to $1.05$ and $0.79$~Mbps, i.e., by factors of $2.4$ and $1.7$, and STAR-RISs and DM-MIMO now add $11\%$ and $8\%$, respectively. The uplink gain is smaller because each smartphone transmits at a fixed $23$~dBm, so its power cannot be redistributed among users. Even with orchestration, the median rates remain around $1$~Mbps when $100$ users share $20$~MHz, so these results illustrate the potential of coordination rather than deployment-level broadband performance.

\section{Open Challenges and Future Directions}
\label{sec:challenges}

Despite the promising gains illustrated in the case study, realizing broadband SD2S connectivity requires addressing several challenges associated with the enabling technologies, their coexistence with terrestrial networks, and the proposed agentic-AI framework. Some of these challenges are discussed below.

\subsection{Practical Realization of Enabling Technologies}
While the proposed framework addresses the coordination of enabling technologies at scale, their practical implementation introduces additional challenges. Large satellite apertures pose difficulties in deployment, thermal management, power consumption, and in-orbit calibration. DM-MIMO requires precise synchronization and timely CSI exchange among moving satellites, while cooperative uplink reception introduces additional ISL overhead. Similarly, STAR-RIS deployment involves challenges related to surface placement, cascaded channel estimation, and adaptation to dynamic satellite geometry. Future research should explore lightweight reconfigurable arrays, efficient satellite clustering, and low-overhead optimization methods leveraging statistical CSI and satellite ephemerides.

\subsection{Interference Management and Coexistence}

Coexistence between SD2S and terrestrial networks requires managing satellite-generated interference in the downlink and aggregate smartphone interference in the uplink. Dynamic satellite coverage, uncertain propagation conditions, and heterogeneous regulatory requirements further complicate interference management. Predictive interference mitigation, adaptive resource allocation, and standardized coordination interfaces between satellite and terrestrial operators represent promising research directions.

\subsection{Scalable and Trustworthy Agentic-AI}
The proposed agentic-AI framework introduces challenges related to LLM inference latency, computational and energy demands, and coordination among distributed agents operating at different timescales. Conflicting decisions across beam, DM-MIMO cluster, STAR-RIS, and coexistence agents must be reconciled to maintain network-wide objectives. Efficient semantic communication, event-triggered orchestration, and lightweight reasoning models could help reduce computational and signaling overhead.
Ensuring trustworthy autonomous operation is equally critical. LLM hallucinations, digital-twin inaccuracies, and adversarial inputs may compromise the reliability of network decisions. Future research should investigate constraint-aware orchestration, digital-twin-assisted policy validation, secure inter-agent communication, and fallback mechanisms for maintaining service continuity.

\subsection{Multi-Operator Orchestration}
As SD2S networks are increasingly shared among satellite operators, MNOs, and spectrum holders, orchestration must extend across administrative boundaries. Each operator is likely to share only limited information, such as aggregated load and interference indicators, rather than detailed user and channel data, which reduces the accuracy of network-wide decisions and of the digital twin. Operators may also pursue competing objectives, such as maximizing their own throughput while protecting their terrestrial users, so the orchestrator must negotiate policies within the limits of spectrum-sharing agreements rather than optimize a single network utility. Addressing these issues requires standardized and secure interfaces between operator-owned agents, privacy-preserving information exchange, explainable decisions, and regulatory frameworks that assign accountability when a coordinated decision degrades the service of a stakeholder.

\section{Conclusion}\label{sec:conclusion}
This work explored the evolution of SD2S connectivity toward broadband services and the fundamental link-budget challenges associated with this transition. We discussed advanced antenna architectures, DM-MIMO, and STAR-RISs as complementary enabling technologies and highlighted the interdependencies among their configuration and resource-allocation decisions. To address these challenges, we proposed a hierarchical agentic-AI framework that coordinates specialized agents through a HAPS-hosted orchestrator and digital-twin-assisted decision-making. An illustrative case study demonstrated how combining these technologies with coordinated optimization can substantially improve downlink and uplink performance. These findings highlight that achieving broadband SD2S connectivity requires not only advances in enabling technologies but also effective coordination of their interdependent decisions. Future research should address orchestration overhead, digital-twin fidelity, multi-operator coordination, and agent security to advance toward autonomous, multi-layer SD2S networks.

\addcontentsline{toc}{section}{References}
\bibliography{references}

\end{document}